\documentclass[twocolumn,prl,superscriptaddress]{revtex4-1}
\usepackage{amsmath}
\usepackage{dcolumn}
\usepackage{bm}
\usepackage{epsfig}
\usepackage{epstopdf}
\usepackage{amsfonts}
\usepackage{amssymb}
\usepackage{mathrsfs}
\usepackage{balance}
\usepackage{multirow}
\usepackage{appendix}
\usepackage{float}
\usepackage{graphicx}
\usepackage{xcolor}
\usepackage[bookmarks=false]{hyperref}
\hypersetup{colorlinks=true,citecolor=blue,linkcolor=blue,urlcolor=blue,pdfstartview=FitH,bookmarksopen=true}

\newcommand{\rev}[1]{\textcolor{blue}{#1}}

\newcommand{\ZZU}{Quantum Information Institute, School of Physics and Laboratory of Zhongyuan Light, Zhengzhou University, Zhengzhou 450001, China}
\newcommand{\SXU}{State Key Laboratory of Quantum Optics and Quantum Optics Devices, Institute of Laser Spectroscopy, Shanxi University, Taiyuan 030006, China}
\newcommand{\HAS}{Institute of Quantum Materials and Physics, Henan Academy of Sciences, Zhengzhou 450046, China}
\newcommand{\NCU}{Department of Physics, Nanchang University, Nanchang 330031, China}
\newcommand{\WIPM}{State Key Laboratory of Magnetic Resonance and Atomic and Molecular Physics, Wuhan Institute of Physics and Mathematics, Innovation Academy of Precision Measurement Science and Technology, Chinese Academy of Sciences, Wuhan 430071, China}
 
\begin{document}
%\title{Observation of quantum advantage of friction in the finite-time Otto engine}
%\title{Observation of quantum advantage of friction without extra quantum resource}
%\title{Observation of quantum advantage of friction induced by quantum tunnelling}
\title{Observation of quantum advantage of inner friction in a finite-time Otto engine}
\author{K.-F. Cui}
\altaffiliation{These authors contributed equally.}
\affiliation{\ZZU} 
\author{Jinfeng Wei}
\altaffiliation{These authors contributed equally.}
\affiliation{\ZZU} 
\author{Xi Wang}
\affiliation{\ZZU} 
\author{Zhe Wang}
\affiliation{\ZZU} 
\author{Yiling Zhan}
\affiliation{\ZZU} 
\author{Jintao Bu}
\affiliation{\ZZU} 
\author{Jianhui Wang}
\affiliation{\NCU}
\author{M. Feng}
\affiliation{\WIPM}
\author{L.-L. Yan}
\email{llyan@zzu.edu.cn}
\affiliation{\ZZU}
\affiliation{\HAS}
\author{Gang Chen}
\email{chengang971@163.com}
\affiliation{\ZZU} 
\affiliation{\SXU} 

\begin{abstract}
Quantum inner friction has potential advantages over classical friction with the assistance of quantum resources. However, there is a fundamental question of whether it is possible to realize this advantage by itself. Here we address this question by analyzing dissipative work in a two-level system and show that quantum inner friction can produce control-dependent negative irreversible dissipative work during the unitary control process to decrease the work input, thus providing a new path to enhance the efficiency of engine. To demonstrate this effect, we design a reference frame-independent unitary control protocol to implement the compression and expansion strokes. Combining this protocol with two isochoric thermalization strokes, we experimentally realize the finite-time quantum Otto engine in a trapped $^{40}$Ca$^+$ ion system and observe a maximum $12\%$ efficiency enhancement beyond the Otto limit. In the measured efficiency phase diagram, we further observe a phase transition from a trivial phase to an enhanced phase, which reveals the competitive relation between quantum inner friction, dissipative work and extra heat absorption. Our results establish quantum inner friction as a constructive resource in nonequilibrium quantum thermodynamics.
\end{abstract}

\maketitle

%\noindent\textbf{\large Introduction-}\\ 
%\noindent 

Friction, commonly arising between bodies in contact and relative motion, always dissipates energy. In quantum systems, friction can arise from fundamentally different mechanisms~\cite{rmp79-1291,prl106-094502,prl109-123604,rmp71-1233,Casimir,Casimire,pr73-360,pr83-34,pra102-050203,prl117-100402,prl123-120401,prl115-090402,
njp16-063011,prr6-043073,entropy12-1885,en22-1060,prl113-260601}. Among them, quantum inner friction occurs when the state of a single quantum system cannot adiabatically follow a time-dependent Hamiltonian~\cite{entropy12-1885,en22-1060,prl113-260601}. With the development of nonequilibrium thermodynamics, quantum inner friction has become a central issue in the finite-time quantum thermal machines~\cite{prl113-260601,sa4-5909,prr5-043185,Berry,pra105-022202,pre101-022127,pre88-012130}. Generally, quantum inner friction is regarded as a detrimental factor to engine performance, since it dissipates energy and invariably reduces the efficiency below the quasistatic limit~\cite{prl113-260601,en22-1060}. Considerable efforts have been devoted to suppressing this negative effect or even showing quantum advantage by the assist of coherence~\cite{science299,pnas108-15097,pre103-032144,prl127-190604,pra108-042614,pra110-052214,prl135-110402}, shortcuts to adiabaticity~\cite{sa4-5909,Berry,pra105-022202,pre101-022127}, or non-Markovian dynamics~\cite{pre101-022127,pre88-012130}. Nevertheless, whether quantum inner friction can produce a genuine quantum advantage by itself remains an open question.
% Nevertheless, whether it is possible to realize the quantum advantage of quantum friction by itself remains open.

 \begin{figure}[hpb]
  	\centering
  %Scheme and control
% \includegraphics[width=8.0cm,height=3.3cm]{Figps.pdf}width=0.9\linewidth
  \includegraphics[width=0.91\linewidth]{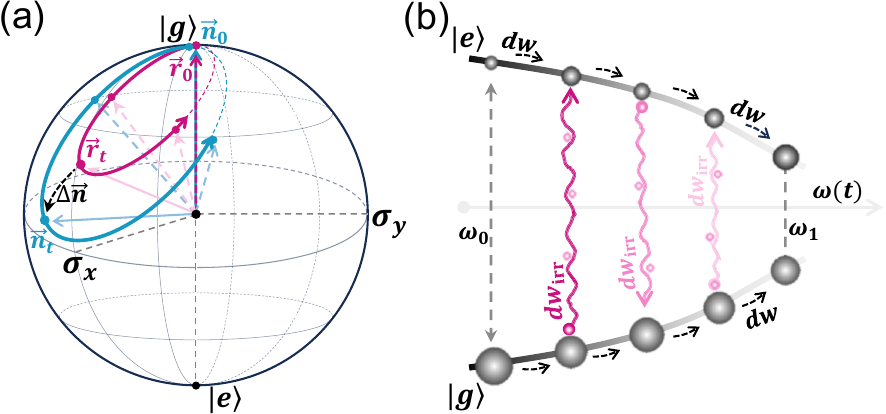}
 \caption{(a) In finite-speed driving process, the instantaneous energy eigenbasis ($\vec{n}_t$) rotates and the system's actual quantum state ($\vec{r}_t$) lags, where the delay $\Delta \vec{n}=\vec{n}_t-\vec{r}_t$ induces a nonadiabatic population transition that acts as a quantum inner friction and manifests thermodynamically as producing the irreversible work. (b) In the unitary control process, the quantum inner friction damps the work-delivery process during a time interval, where a dissipative work $dw_{\rm irr}=2\xi dw_0$~\cite{SM} induced by the nonadiabatic population transitions reduces the actual work to $dw=-dw_0+dw_{\rm irr}$ with the quasistatic work $dw_0=-(P_e-P_g)d\omega/2$. 
 }
 \label{Figps}
 \end{figure} 
  
\begin{figure*}[hptb]
 	\centering
 	%Experimental demonstration of asymmetric heat engine
\includegraphics[width=17.5cm,height=8.0cm]{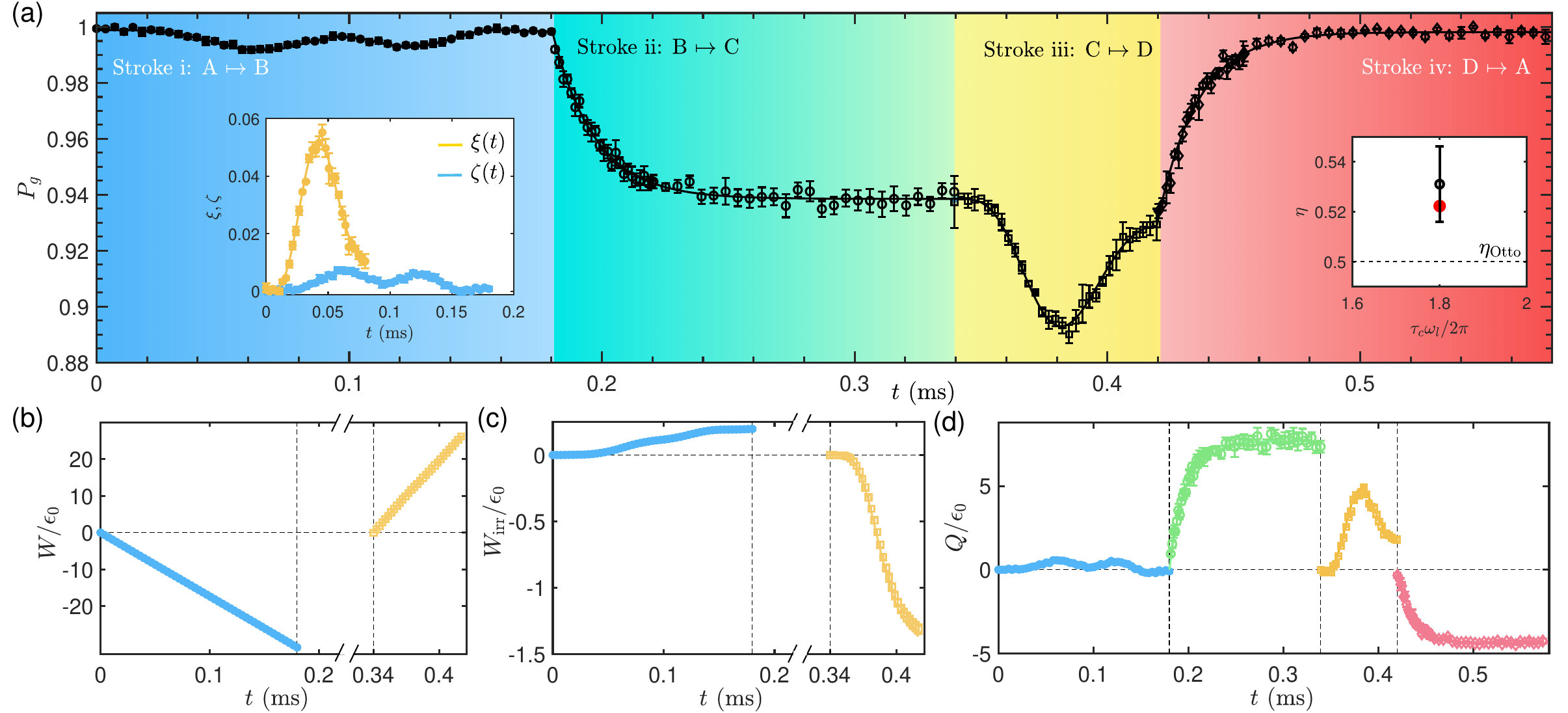}
\caption{\textbf{Experimental demonstration of the advantage of quantum inner friction}. (a) Evolution of ground state population ($P_g$) under different engine strokes of an asymmetric quantum Otto heat engine in the positive temperature domain, where the durations $\tau_c=7.2\tau_0$ and $\tau_e=3.2\tau_0$, and the effective temperatures $T_l=0.16(7) T_0$ and $T_h=0.73(2) T_0$, corresponding to the ground-state populations $P_g^l=0.998(1)$ and $P_g^h=0.938(2)$ with the numbers in brackets denoting the measurement uncertainties. Insets: (left) the evolution of friction coefficients and (right) the efficiency of Otto engine. (b) The work output ($W$) of the heat engine and (c) the irreversible dissipative work $W_{\rm irr}$ induced by quantum inner friction during the unitary compression (blue data) and expansion (yellow data) strokes, respectively. (d) Heat exchange $Q$ of the heat engine during all engine strokes. The dotted data and solid curves denote the experimental data and numerical calculations, respectively. Here $\omega_l/2\pi=10$~kHz, $\omega_h/2\pi=20$~kHz, characteristic timescale $\tau_0=25$~$\mu$s, temperature and energy units are given as $T_0=\hbar\omega_l/k_B=0.48$~$\mu$K and $\epsilon_0=\hbar\omega_l=6.63\times 10^{-30}$~J, respectively. }
\label{Fig2}
\end{figure*} 

Here we address this question by considering quantum inner friction in a driving two-level system. During the finite-time driving evolution, as shown in Fig.~\ref{Figps}(a), the noncommutation of driving Hamiltonian at different times induces the quantum inner friction to damp the work-delivery process of system~\cite{prl123-240601,entropy19-136,pre103-032130}, where we show that the dissipative work can be negative and create a positive effect in the work input process by decreasing the work consumption. Applied to the finite-time Otto engine~\cite{prl109-203006,pre93-022122,prx7-031044,prl120-170601,prl122-110601,pra99-062103,pre102-052131,prxq2-040328,
pre106-024123,pra106-052202,nc13-6225,pre107-044127,pre107-054110,pre108-014118,pre108-034106,pra107-032220,pra109-022207,
prl132-260403,pre110-014132,pra111-012203,pre111-064116,pra112-052215}, the negative dissipative work counteracts extra heat absorption and decrease the work consumption, thereby allowing the efficiency advantage of exceeding the Otto limit. By experimentally constructing a spin Otto engine~\cite{prl113-140601,prl115-190601,prl125-166802,prl128-090602,prxq3-040334} in a trapped $^{40}$Ca$^+$ ion system~\cite{sci352-325,prl123-080602,nc123-080602,prl130-110402,prl132-180401} (see End Matter), we observe an efficiency enhancement of $6.2\%$ beyond the Otto limit, providing a direct evidence for this quantum advantage. 

\textit{Dissipative work of quantum inner friction$-$}As shown in Fig.~\ref{Figps}(b), we consider a two-level system driven by a time-dependent Hamiltonian, where the nonadiabatic population transition, acting as a quantum inner friction, produces an irreversible dissipative work~\cite{SM} as 
\begin{equation}
W_{\rm irr}=\frac{2W_0}{\tau}\int_0^{\tau}\xi(t)dt,
\end{equation}
where $\tau$ denotes the duration, $\xi(t)$ is the friction-related adiabatic coefficient, and the quasistatic work $W_0\equiv-(\omega_1-\omega_0)(P_e-P_g)/2$ with $P_{g,e}$ and  $\omega_{0}$ ($\omega_1$) denoting the initial population of lower (upper) energy state and the initial (final) energy of two-level system, respectively. Deducting the dissipative work from the quasistatic value, the actual work can be obtained as $W=-W_0+W_{\rm irr}$. In the adiabatic limit $\tau\to\infty$, it has $\xi(t)\to 0$ and $W_{\rm irr}\leq 2W_0\max(\xi) \to 0$.

Since the adiabatic coefficient $\xi(t)$ is always non-negative, the sign of $W_{\rm irr}$ is inherited from $W_0$. For a positive effective temperature ($P_g>P_e$), when the energy gap increases ($\omega_1>\omega_0$), the nonadiabatic transitions drive population upward against the growing gap, generating $W_{\rm irr}\geq 0$ that behaves conventionally, i.e., damping work output and dissipating work. However, when the energy gap decreases ($\omega_0>\omega_1$), the nonadiabatic mechanism prevents the external work input into the system, producing $W_{\rm irr}\leq 0$ and reducing the net work input. This control-dependent behaviour, revealing a dual role of quantum inner friction and having no analogue in the classical counterpart, enables the efficiency advantage of heat engines over the classical limit.

\textit{Efficiency enhancement of Otto engine$-$}In the cycle of quantum Otto engine (see the End Matter), quantum inner friction exists in the finite-time unitary compression and expansion strokes, producing the corresponding irreversible dissipative work~\cite{SM} as
\begin{equation}
W_{\rm irr}^c=\frac{2W_0}{\tau_c}\int_0^{\tau_c}\xi(t)dt, \quad W_{\rm irr}^e=\frac{2W_1}{\tau_e}\int_0^{\tau_e}\zeta(t)dt, 
\end{equation}
where $\xi(t)$ and $\zeta(t)$ are the corresponding adiabatic coefficients, and the quasistatic work is given as $W_0=(\omega_h-\omega_l)(2P_g^l-1)/2$ and $W_1=-(\omega_h-\omega_l)(2P_g^h-1)/2$, respectively, with $P_g^l$ ($P_g^h$) denoting the ground state population of system at thermal equilibrium state with the cold (hot) bath. Since $\xi(t),\zeta(t)\geq 0$, the dissipative work satisfies $W_{\rm irr}^c\geq 0$ and $W_{\rm irr}^e\leq 0$ in the positive temperature regime $T_{l,h}>0$. In the adiabatic limit, $\xi\propto \tau_c^{-2}$ and $\zeta\propto \tau_e^{-2}$, making the dissipative work scale as $W_{\rm irr}^c\propto \tau_c^{-2}\approx 0$ and $W_{\rm irr}^e\propto \tau_e^{-2}\approx 0$, and the engine recovers the Otto limit. 

\begin{figure*}[htpb]
 	\centering
\includegraphics[width=17.8cm,height=6.0cm]{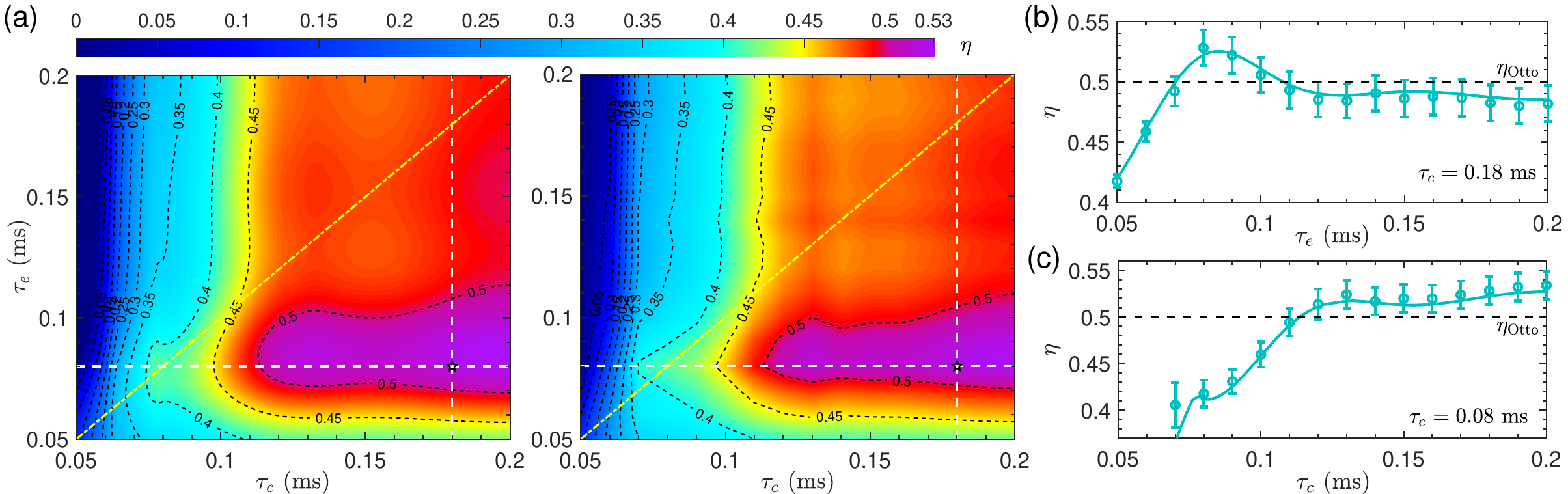} 
\caption{\textbf{Efficiency of the engine in the positive temperature domain.} (a) Phase diagram of the efficiency $\eta$ for different durations of compression and expansion strokes, where the Otto limit divides the $\tau_c\leftrightarrow\tau_e$ phase diagram into two operating regimes: a trivial efficiency phase and an enhanced efficiency phase. The left and right panels show the numerical simulation and experimental measurement, respectively. The yellow dot-dashed line shows the results of the symmetric heat engine (i.e., $\tau_c=\tau_e$), and the black star denotes the parameters used in Fig.~\ref{Fig2}. (b) and (c) Corresponding cross sections along the white dashed lines of $\tau_c=7.2\tau_0$ and $\tau_e=3.2\tau_0$. All the other parameters are the same as those in Fig.~\ref{Fig2}.}
\label{Fig3}
\end{figure*} 

In the finite-time Otto engine cycle, the efficiency can be obtained as 
\begin{equation}
	\eta = (1+\eta_{\rm irr})\eta_{\rm Otto},\quad 	\eta_{\rm Otto}=1-\frac{\omega_l}{\omega_h}, 
	\label{eq:efficiency}
\end{equation}
where $\eta_{\rm Otto}$ is the classical Otto limit and the efficiency gain $\eta_{\rm irr}$, arising from quantum inner friction~\cite{SM}, is characterized as $\eta_{\rm irr}=-(\kappa_{\rm irr}+\kappa_Q)/(1+\kappa_Q)$ with the relative contributions of dissipative work and additional heat absorption in the unitary strokes corresponding to
\begin{equation}
	\kappa_{\rm irr}=\frac{W_{\rm irr}^c+W_{\rm irr}^e}{W_0+W_1}, \ \kappa_Q=\frac{\mathfrak{u}[Q_c]Q_c+\mathfrak{u}[Q_{e}]Q_e}{Q_h}\geq 0,
	\label{eq:eta_irr}
\end{equation}
with $\mathfrak{u}[\cdot]$ being the Heaviside function 	and $Q_{c,e}$ ($Q_h$) denoting the heat exchanges during two unitary strokes (endothermic stroke).

To surpass the Otto limit, the condition $\eta_{\rm irr}>0$ must be satisfied, which requires $\kappa_{\rm irr}<0$, and to further yield a finite work output, i.e., $W_0+W_1>0$, it requires $W_{\rm irr}^c+W_{\rm irr}^e<0$, which limits the dissipative work done by quantum inner friction over the entire Otto engine cycle to be negative and is impossible for its classical counterpart.  Therefore, a quantum advantage of friction can be identified in a quantum nonadiabatic process when a negative total dissipative work is observed. In the following, we experimentally demonstrate this advantage by tuning the friction associated with the unitary strokes. Owing to the temperature dependence of dissipative work, we further classify the Otto engine into three categories: (i) positive temperature Otto engine ($T_{l,h}>0$), (ii) negative temperature Otto engine ($T_{l,h}<0$)~\cite{prl122-240602} and (iii) cross-temperature domain Otto engine ($T_{l}>0,T_{h}<0$). Besides, the symmetric quantum Otto engine always falls below the Otto limit since dissipative work generated in the compression and expansion strokes cancels out while an additional heat absorption arising from nonadiabatic state transition degrades the efficiency. We therefore construct an asymmetric Otto engine in the experiment by employing the asymmetric unitary strokes~\cite{pre108-014118}.

\textit{Observation of quantum advantage$-$}Firstly, we focus on a quantum Otto engine operating in the positive temperature regime, where the finite-time unitary process is driven by a reference frame-independent (RFI) unitary control protocol (see End Matter). In this regime, the ground-state populations satisfy $P_g^{l,h}>0.5$, which yields $W_0>0$ and $W_1<0$, and consequently $W_{\rm irr}^c>0$ and $W_{\rm irr}^e<0$. Thus, the duration of the compression stroke is prolonged to reduce the dissipative work $W_{\rm irr}^c$, while the expansion stroke is accelerated to increase the negative dissipative work. In Fig.~\ref{Fig2}, we experimentally demonstrate the quantum advantage of friction by realizing an asymmetric quantum Otto engine with a duration ratio $\tau_c/\tau_e=9/4$. In this case, as shown in Fig.~\ref{Fig2}(c), a negative total dissipative work induced by the quantum inner friction is observed, and the efficiency of the Otto engine reaches $\eta=0.531~(15)$, in good agreement with the numerical result $\eta=0.523$. This value exceeds the Otto limit $\eta_{\rm Otto}=0.5$ by approximately $6.2\%$.

\begin{figure*}[htpb]
 	\centering
\includegraphics[width=7.8cm,height=7.2cm]{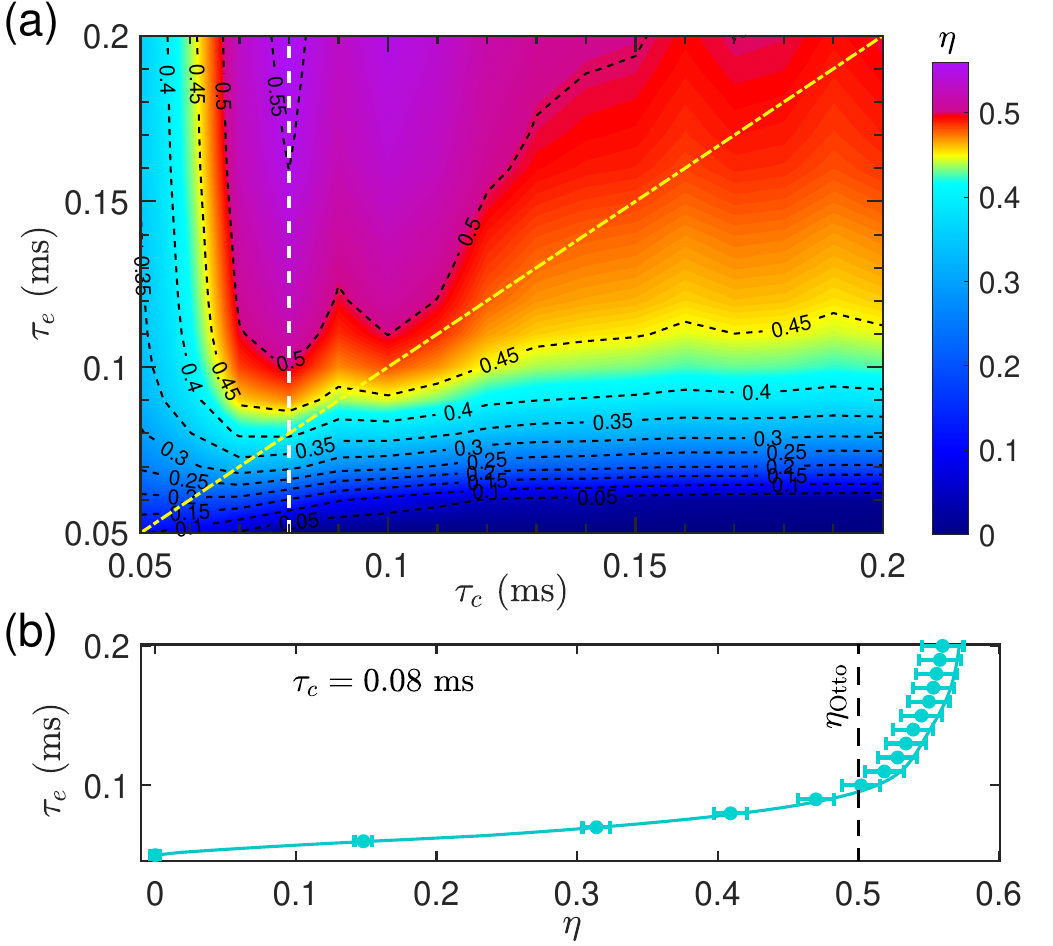}\includegraphics[width=10.2cm,height=7.2cm]{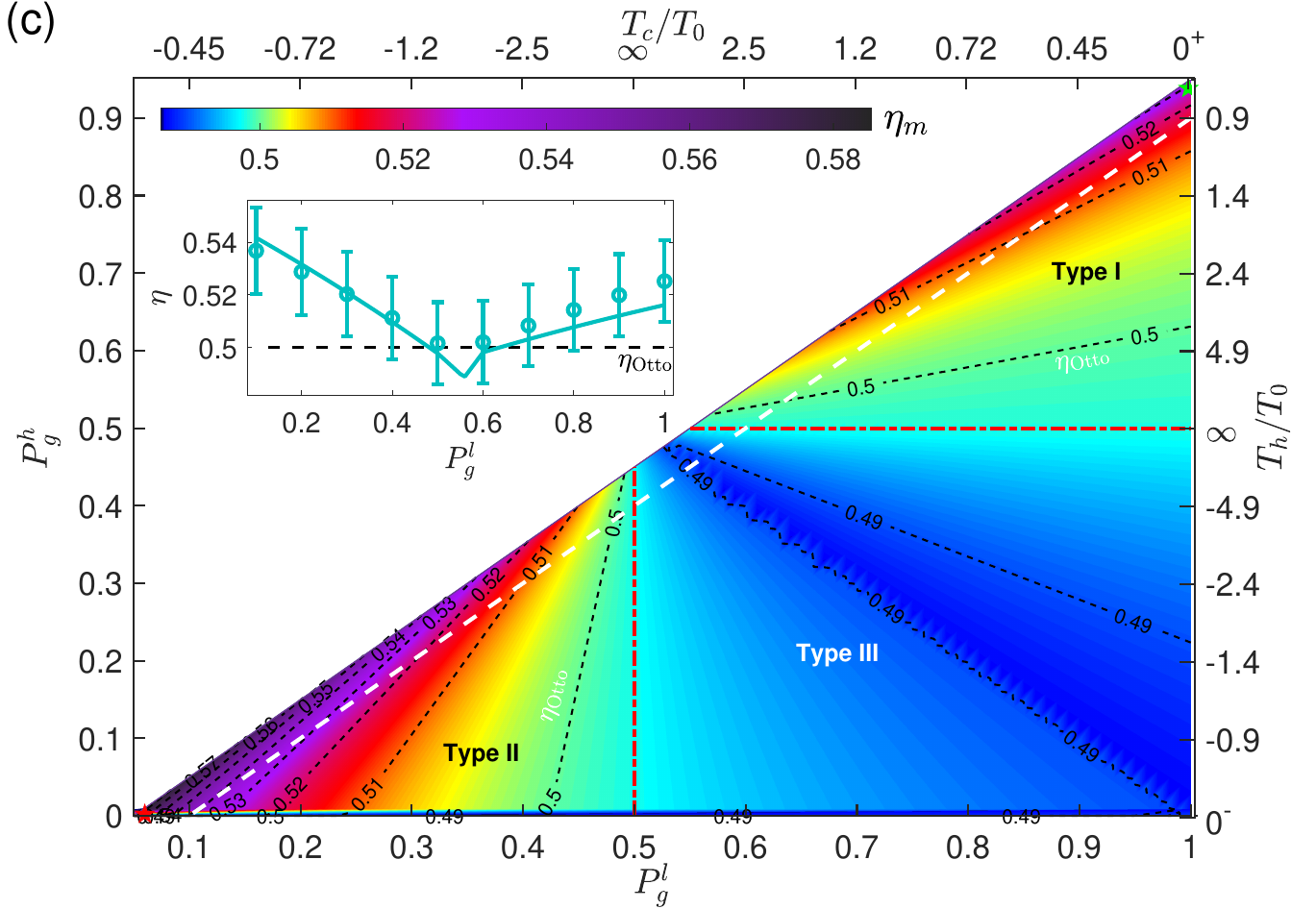}
\caption{\textbf{Efficiency of Otto engine in the full temperature range}. (a) Experimentally measured $\tau_c\leftrightarrow\tau_e$ phase diagram of efficiency in the negative temperature regime, where the effective temperatures of the low and high temperature baths are $T_l=-0.36(1) T_0$ and $T_h=-0.32(14) T_0$. (b) Corresponding sectional profile for the duration $\tau_c=\rev{3.2}\tau_0$ along the white dashed lines in panel (a). (c) Optimal efficiency of Otto heat engine under different effective temperatures $T_c$ and $T_h$, where the optimal efficiency is defined as $\eta_m=\max_{\tau_c} \eta(\tau_c)$ with $\tau_c\in[2,8]\tau_0$ for a fixed $\tau_e=3.2\tau_0$ in the positive temperature regime, and $\eta_m=\max_{\tau_e} \eta(\tau_e)$ with $\tau_e\in[2,8]\tau_0$ for a fixed $\tau_c=3.2\tau_0$ in the negative temperature regime. The green and red star markers indicate the parameter sets used in Fig.~\ref{Fig3} and Fig.~\ref{Fig4}(a), respectively. Inset: measured efficiency along the white dashed line in (c) for a given population difference $\Delta P_g=P_g^l-P_g^h=0.1$. %The dotted data points and curve are obtained by the experimental measurements and numerical simulation, respectively.
}
\label{Fig4}
\end{figure*} 

To further evaluate the effect of quantum inner friction on the efficiency of the quantum Otto engine, we experimentally measure the $\tau_c\leftrightarrow\tau_e$ phase diagram of efficiency in Fig.~\ref{Fig3}(a). The measured data agree with the numerical results within experimental uncertainties, and a quantum advantage of friction is consistently observed. The maximal efficiency obtained in the experiment reaches $\eta=0.534~(15)$, corresponding to an enhancement of approximately $6.8\%$ at the compression duration $\tau_c=0.2$~ms and expansion duration $\tau_e=0.08$~ms. This result well confirms the corresponding numerical result $\eta=0.527$ within experimental errors. By further increasing the segmentation precision of $\tau_e$, as shown in Fig.~\ref{Fig3}(a), the numerical optimal efficiency can reach $\eta=0.53$ at the maximal duration $\tau_c=0.2$~ms and optimal expansion duration $\tau_e=0.085$~ms~\cite{SM}. Limited by the experimental segmentation precision, this optimal efficiency is not directly observed in the experiment, however, the overall trend of phase diagram indicates that the optimal durations of experiment and numerical simulation are consistent. 

Fig.~\ref{Fig3}(b) further reveals an optimal nonadiabatic transition that maximizes the negative dissipative work. This optimum arises because a duration that is too short fails to complete the transition, while a duration that is too long makes the process increasingly adiabatic and suppresses it. Meanwhile, Fig.~\ref{Fig3}(c) further corroborates our findings that a larger $\tau_c$ effectively reduces the dissipative work induced by quantum inner friction and consequently enhances the engine efficiency. In addition, the yellow dot-dashed line in Fig.~\ref{Fig3}(a) shows that the efficiency of a symmetric finite-time quantum Otto engine cannot reach the Otto limit due to extra heat absorption. Similar to its classical counterpart, the Otto limit is recovered in the adiabatic regime (see Fig.~\ref{Fig3}(a)). 

\textit{Phase transition of efficiency$-$}Otto limit in Fig.~\ref{Fig3}(a) reflects a competition among the additional heat absorption, work dissipation, and negative dissipative work generated during the unitary control process. A balance boundary is reached at $\kappa_{\rm irr}+\kappa_Q=0$, where the negative dissipative work induced by friction exactly compensates the work dissipation and additional heat absorption. This boundary divides the $\tau_c\leftrightarrow\tau_e$ phase diagram into two distinct phases. Outside the boundary lies a trivial phase, in which the efficiency remains lower than the Otto limit even though a negative dissipative work is induced by friction. Inside the boundary, an enhanced efficiency phase emerges, where the negative dissipative work generated by friction overcomes both the additional heat absorption and the work dissipation associated with friction. A complementary behaviour is also observed in Fig.~\ref{Fig4}(a,b), where the optimal efficiency, achieved at $\tau_c=0.08$~ms and $\tau_e=0.2$~ms, reaches $\eta=0.560~(15)$, approximately $12\%$ enhancement beyond the Otto limit. 

To explore the quantum advantage of friction over the entire temperature range, we numerically calculate the efficiency enhancement induced by quantum inner friction in the $P_g^l\leftrightarrow P_g^h$ (i.e., $T_l\leftrightarrow T_h$) phase diagram, as shown in Fig.~\ref{Fig4}(c). The result shows that the maximal efficiency reaches $\eta=0.583$, corresponding to an enhancement of about $17\%$, and the efficiency of a type (iii) Otto engine cannot surpass the Otto limit, since the dissipative work always remains positive in this regime. Moreover, a smaller temperature difference between cold and hot baths leads to a larger efficiency enhancement, since a smaller temperature difference produces a smaller work output, thereby amplifying the relative contribution of dissipative work to the total output work. However, the experimental measurement difficulty increases significantly in this regime. Due to the experimental challenge of identifying the optimal efficiency through parameter scanning, the parameter ranges in Fig.~\ref{Fig4}(c) are restricted, and as an example we experimentally demonstrate the enhancement of efficiency over a wide temperature range along a fixed population difference (see the inset of Fig.~\ref{Fig4}(c)).   

\textit{Conclusions$-$}In conclusion, we have found a physical mechanism that quantum inner friction can exhibit a quantum advantage by producing a negative dissipative work. This quantum advantage is experimentally observed using a reference frame-independent unitary control protocol combined with an asymmetric Otto engine. Within this control framework, the energy, work and heat of the Otto engine can be defined in the same reference frame, without introducing coherence as an additional resource to enhance the efficiency. We experimentally observe a negative dissipative work generated by quantum inner friction, a feature that has no counterpart in classical friction. Furthermore, an efficiency enhancement of up to $12\%$ beyond the Otto limit is achieved, providing a direct experimental evidence of the quantum advantage of quantum inner friction. We also establish a phase diagram of efficiency, in which the Otto limit divides the $\tau_{c}$--$\tau_{e}$ parameter space into a trivial efficiency phase and an enhanced efficiency phase. We believe that our results may open new directions in exploring quantum inner friction and finite-time thermodynamics.

%\balance %

\textit{Acknowledgement$-$}This work is supported by the National Key Research and Development Program of China under Grant No. 2022YFA1404500, by Cross-disciplinary Innovative Research Group Project of Henan Province under Grant No. 232300421004, National Natural Science Foundation of China under Grant Nos. 12322410, U24A2015, U21A20434, 12074346, 12274376, 12374466, 12074232, 12125406, 12504591, by Natural Science Foundation of Henan Province under Grant Nos. 232300421075, 242300421212, 252300421207, by Major science and technology project of Henan Province under Grant No. 221100210400, by the China Postdoctoral Science Foundation under Grants No. BX20250179. 

%\textit{Data availability$-$}The data that support the findings of this Letter are not publicly available upon publication because it is not technically feasible and/or the cost of preparing, depositing, and hosting the data would be prohibitive within the terms of this research project. The data are available from the authors upon reasonable request.

%\cleardoublepage

%\balance

%\clearpage

%\newpage

\begin{widetext}
\subsection{\large End Matter}
\end{widetext}
 
\begin{figure}[htpb]
  	\centering
%  %Scheme and control
% \includegraphics[width=17.5cm,height=4.9cm]{Fig1s-1.pdf}
 \includegraphics[width=0.95\linewidth]{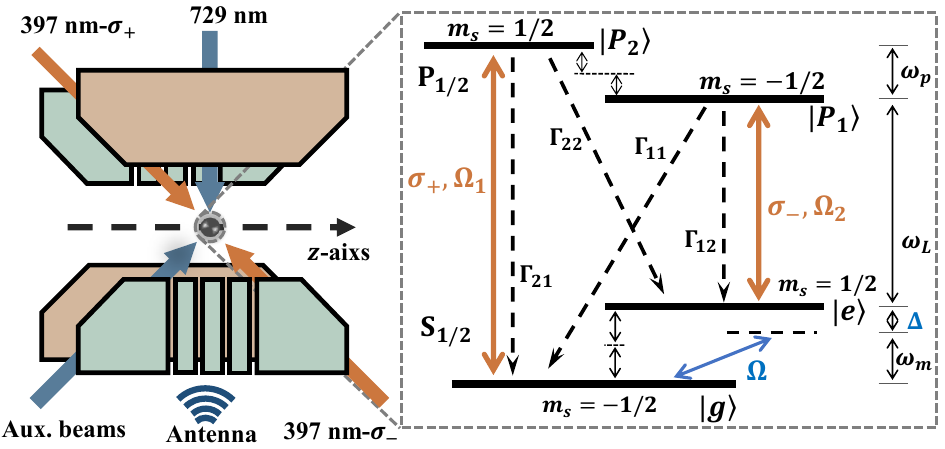}
 \caption{\textbf{Set-up of our experimental system}. The red and green electrodes correspond to the radio-frequency (rf) and direct-current (dc) electrodes, which are used to trap ion and control its position, respectively. The inset shows the relevant energy-levels to implement the quantum Otto engine, where the effective dual dissipative processes $|e\rangle\mapsto |g\rangle$ and $|g\rangle\mapsto |e\rangle$ are realized by the assistance of dual 397~nm-$\sigma_{\mp}$ lasers, respectively, while the unitary control process is implemented by the microwave driving. }
 \label{Figs1}
 \end{figure}

\textit{Experimental setup$-$}As shown in Fig.~\ref{Figs1}, our trap is a five-segment linear ion trap fabricated by CIQTEK, in which a single $^{40}\text{Ca}^{+}$ ion is confined at the trap center by an rf drive at $\omega_{\rm RF}/2\pi = 43.83~\mathrm{MHz}$. With a driving power of approximately 4 W, the resulting secular frequencies are $(\omega_x, \omega_y, \omega_z)/2\pi = (1.89, 1.85, 0.36)~\mathrm{MHz}$ where the weakest trapping direction defines the trap-$\hat{z}$ axis. The Otto engine implemented with a two-level system is encoded in two Zeeman sublevels of the $|4\mathrm{S}_{1/2}\rangle$ ground state, defined as $|g\rangle \equiv |4\mathrm{S}_{1/2}, m_s=-1/2\rangle$ and $|e\rangle \equiv |4\mathrm{S}_{1/2}, m_s=1/2\rangle$. A magnetic field of 9.485~G is applied in the horizontal plane at an angle of $45^\circ$ relative to the $\hat{z}$ axis, yielding an energy splitting of $\omega_s/2\pi = 26.55~\mathrm{MHz}$ between the states $|e\rangle$ and $|g\rangle$, and $\omega_p/2\pi = 8.85~\mathrm{MHz}$ between the Zeeman sublevels of the $|4\mathrm{P}_{1/2}\rangle$ state. Several auxiliary laser beams, including two 397~nm beams for precooling and Doppler cooling, one 866-nm beam and one 854-nm beam for repumping, are applied perpendicular to the trap $z$-axis. When the frequencies of the 397~nm and 866~nm lasers are tuned close to resonance, the ion in both the Zeeman $|4\mathrm{S}_{1/2}\rangle$ sublevels emits strong fluorescence at a rate of approximately 60 kcps. A 729~nm laser is applied perpendicular to the magnetic field direction to shelve the $|e\rangle$ state into the dark $|3\text{D}_{5/2}\rangle$ manifolds, where the fluorescence count rate is below 1 kcps. By applying a sequence of pulses on the $|4\textrm{S}_{1/2}, m_s=+1/2\rangle $ to $|3\textrm{D}_{5/2}, m_s=+1/2\rangle$ and $|4\textrm{S}_{1/2}, m_s=+1/2\rangle $ to $|3\textrm{D}_{5/2}, m_s=+5/2\rangle$ transitions, the shelving fidelity exceeds 99.5\%.

\begin{figure}[htpb]
 	\centering
 %Scheme and control
\includegraphics[width=8.0cm,height=8.0cm]{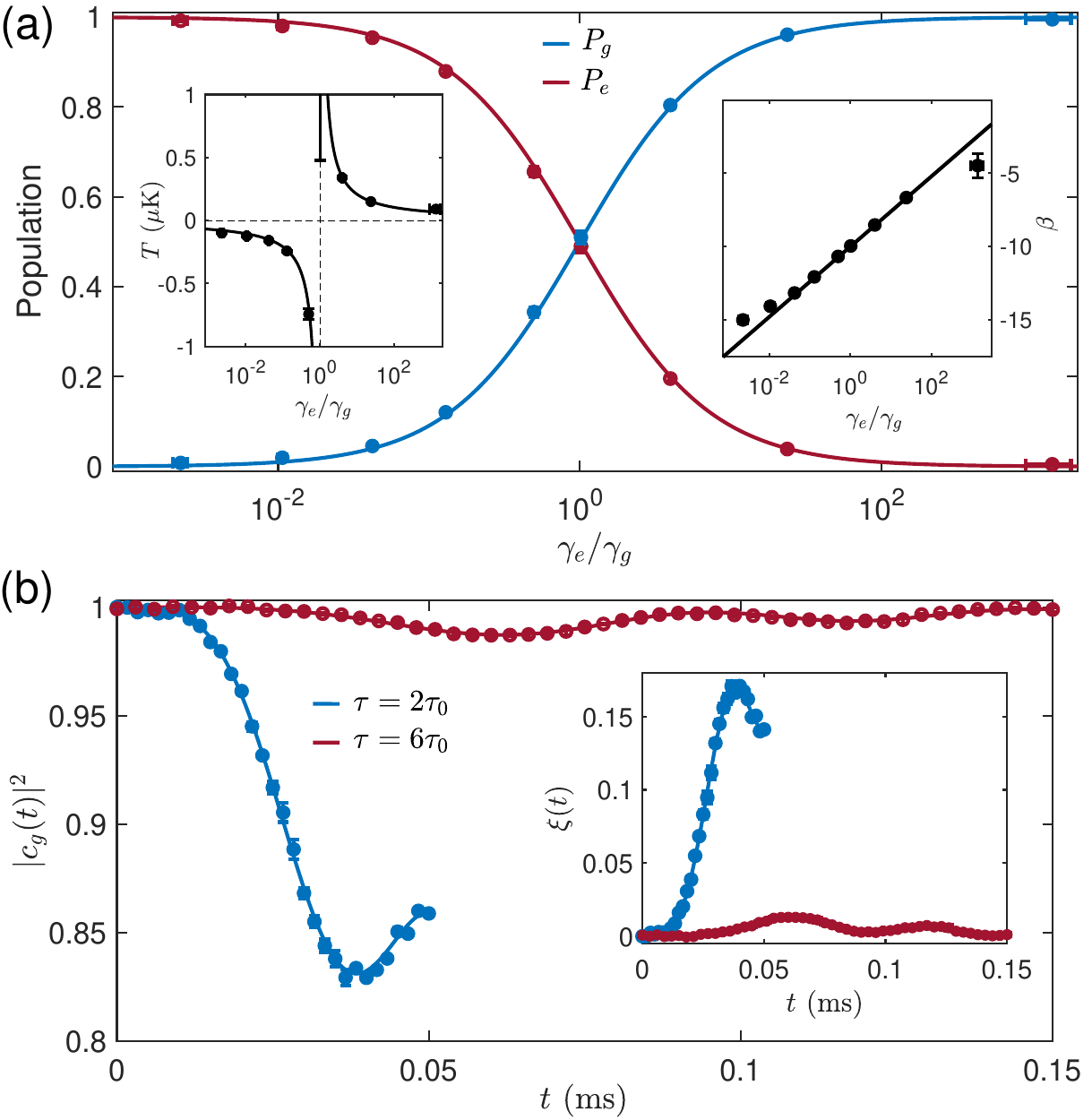}
\caption{\textbf{Experimental realization of quantum Otto engine.} (a) Measured steady state populations under different dissipative ratios $\gamma_e/\gamma_g$, where $\gamma_{g,e}$ denote the dissipative rates of $|g\rangle$ and $|e\rangle$, respectively. The inset shows the effective temperature of the two-level system with energy splitting $\hbar\omega_l$, and the right panel displays the rescaled inverse temperature parameter $\beta=1/k_BT$. (b) Measured population evolution of the ground state $|g(t)\rangle$ under the RFI unitary protocol $H(t)$ implemented by microwave driving under the parameters in Fig.~\ref{Fig2}. }
\label{Fig1p}
\end{figure}

To realize the incoherent isochoric strokes, as shown in the inset of Fig.~\ref{Figs1}, two counter-propagating circularly polarized 397~nm laser beams are applied. The first beam (denoted as the 397~nm $\sigma_+$) drives the electric dipole transition from the $|4\textrm{S}_{1/2}, m_s=-1/2\rangle$ state to the $|4\textrm{P}_{1/2}, m_s=+1/2\rangle$ state. Benefiting from the short lifetime (only 7.1~ns, corresponding to a natural decay rate $\Gamma/2\pi = 22.4~\mathrm{MHz}$) of the $|\textrm{P}_{1/2}\rangle$ state, the ion rapidly decays back to both sublevels of the $|4\textrm{S}_{1/2}\rangle$ ground state with fixed branching ratios and a negligible population in the excited state.  For $|4\textrm{P}_{1/2}\rangle$, the branching ratio is $(\Delta m=0)/(\Delta m=\pm 1)=1/2$ with $\Delta m$ denoting the change in magnetic quantum number, which gives the decay rate in Fig.~\ref{Fig1p}(a) satisfying the relations $\Gamma_{12}/\Gamma_{11}=2$ and $\Gamma_{21}/\Gamma_{22}=2$. As a result, this 397-$\sigma_+$ beam produces an effective dissipation channel from $|g\rangle$ state to $|e\rangle$ state with the dissipative rate $\gamma_g = \Omega^2_1/3\Gamma$ with the Rabi frequency $\Omega_1$ of  397~nm $\sigma_+$-beam. Similarly, the other beam, denoted as 397~nm $\sigma_-$, couples the $|4\textrm{S}_{1/2}, m_s=+1/2\rangle$ state to the $|4\textrm{P}_{1/2}, m_s=-1/2\rangle$ transition, inducing the effective dissipation channel from $|e\rangle$ to $|g\rangle$ with the dissipative rate $\gamma_e = \Omega^2_2/3\Gamma$. Since we make two 397~nm lasers resonant with the corresponding transition, we can obtain the frequency difference of them as $\omega_L^{+}-\omega_L^{-}=\omega_s+\omega_p$. 

The thermalization process is then implemented through these two independent dissipative channels~\cite{prl128-050603}, and the effective temperature of the two-level system, defined as $T=\hbar\omega/(k_B\log P_{g}/P_e)$ with $P_{g,e}$ denoting the populations of  thermal equilibrium states (i.e., steady-state), can be controlled by tuning the ratio of dissipative rates following the relation $P_g/P_e=\gamma_e/\gamma_g$~\citep{SM} (see Fig.~\ref{Fig1p}(a)). Additionally, two extra dephasing processes with rates $2\gamma_g$ and $2\gamma_e$ arise from other decay branches (i.e., $\Gamma_{12,21}$) of excited states. These processes accelerate the thermalization process but do not affect the final equilibrium states and corresponding temperatures.

The time-dependent control fields with frequency $\omega_m$ are generated by an arbitrary waveform generator and delivered to the ion through an antenna placed in the horizontal plane perpendicular to the $\hat{z}$-axis, driving the transition between the states $|e\rangle$ and $|g\rangle$. Without exceeding a maximum coupling of 10~kHz, both the coupling strength and detuning can be precisely tuned in time, thereby enabling the implementation of the compression and expansion strokes of the heat engine. 

\textit{RFI unitary control protocol$-$}To demonstrate the quantum advantage of friction, instead of the reference frame-dependent unitary control protocol~\cite{prl113-140601,prl115-190601,prl123-240601}, we realize the two unitary strokes with the following RFI unitary control protocol, implemented by the Hamiltonian
\begin{equation}
H(t)=\frac{\omega(t)}{2}\left(  \sigma_z+\frac{\tau_0}{\tau}\sin\frac{\pi t}{\tau}\sigma_x\right),
\end{equation}
where $\tau_0=\pi/2\omega_l$ is a characteristic time scale, $\sigma_{x,z}$ are the usual Pauli operators, and the time-dependent frequency is given by $\omega(t)=\omega_l(1-t/\tau)+\omega_h t/\tau$ with $\tau$ denoting the control duration and $\omega_{l,h}$ being the energy splitting of the two-level system. The first term makes the system always remain in the $\sigma_z$ reference frame, where the Hamiltonian returns to its initial form at the end of each stroke, so that the internal energy, work, and heat are consistently defined within a single reference frame throughout the cycle~\cite{pre76-031105}. The second term introduces a control process whose degree of nonadiabaticity is governed by the duration $\tau$. As $\tau$ increases, nonadiabatic population transfer decreases and the control becomes adiabatic. 

Assuming that the system is initially prepared in the state $\rho_0=|c_g(0)|^2|g\rangle\langle g|+|c_e(0)|^2|e\rangle\langle e|$ where $|g\rangle$ and $|e\rangle$ denote the lower and upper states of the two-level system, respectively, the population evolution of the state $|g\rangle$ can be obtained as $|c_g(t)|^2=(1-\xi)|c_g(0)|^2+\xi |c_e(0)|^2$, where the adiabatic coefficient is obtained as $\xi(t)=|\langle e| U|g\rangle|^2$~\cite{SM}, and the evolution operator is given by $ U(t)=\mathcal{T}\exp(-i\int_0^{t}H(\tau) d\tau)$ with $\mathcal{T}$ denoting the time-ordering operator. In the adiabatic limit $\tau\gg\tau_0$, the evolution operator can be simplified to $U=\cos\theta-i\sin\theta (\sigma_z+2\lambda\sigma_x/\pi)$, where the adiabatic ratio is defined as $\lambda=\tau_0/\tau$ and the length of control process is $\theta=(\omega_l+\omega_h)\tau/4$. This leads to the adiabatic coefficient $\xi=4\lambda^2|\sin\theta|^2/\pi^2\propto \lambda^{2}\ll 1$, confirming the suppression of nonadiabatic population transitions. In Fig.~\ref{Fig1p}(b), we experimentally demonstrate the unitary control process for different durations and confirm that it satisfies the adiabatic criterion~\cite{SM}. 

\textit{Work and heat in unitary control process$-$}Since the internal energy of the system is given by $E=\text{Tr}[H\rho]=\sum_n E_n p_n$, where $E_n$ and $p_n$ denote the eigenvalues of Hamiltonian $H$ and the probability distribution of the density matrix $\rho$ projected onto the $n$th eigenstate $|\varphi\rangle_n$ of $H$, the differential form of the internal energy can be written as $dE=\sum_n(dW_n+dQ_n)$, where $dW_n=p_n dE_n$ and $dQ_n=E_n dp_n$~\cite{pre76-031105}. Here the work corresponds to energy changes without entropy variation, whereas the heat corresponds to energy changes associated with entropy variation. 

In our RFI unitary control protocol, we set the frame unchanged and define the energy, work and heat in the frame of $\sigma_z$, i.e., $dW_n=(|c_e(t)|^2-|c_g(t)|^2)d\omega(t)/2$ and $dQ_n=\omega(t) d(|c_e(t)|^2-|c_g(t)|^2)/2$. Therefore, the work performed during the unitary control process can be expressed as $W(\tau)=2^{-1}\int_0^{\tau} (|c_e(t)|^2-|c_g(t)|^2)d\omega(t)=-W_0\big[1-2\tau^{-1}\int_0^{\tau} \xi(t)dt\big]=-W_0+W_{\rm irr}$ (see Supplementary Information section 4), where the adiabatic coefficient is $\xi(t)=|\langle e| U(t)|g\rangle|^2$, the quasistatic work is $W_0\equiv -(\omega_{1}-\omega_0)(|c_e(0)|^2-|c_g(0)|^2)/2$ with $\omega_0$ and $\omega_1$ corresponding to the initial and final frequencies of the control process, and the dissipative work arising from the quantum inner friction is $W_{\rm irr}=2W_0\tau^{-1}\int_0^{\tau} \xi(t)dt$ in the finite-time dynamical process. 

In particular, if $\omega_1-\omega_0\geq 0$ and $|c_g(0)|^2\geq|c_e(0)|^2$, the system delivers work since $-W_0\leq 0$, while dissipating work due to $W_{\rm irr}\geq 0$. In the adiabatic limit, the adiabatic coefficient scales as $\xi(t)\propto \tau_0^2/\tau^2$, which leads to $W_{\rm irr}\propto \tau_0^2/\tau^2\approx 0$ and $W(\tau)\approx-W_0$. By contrast, in the finite-time regime, $\xi(t)\geq 0$ holds in general, yielding $|W(\tau)|<|W_0|$ and $W_{\rm irr}>0$. As a consequence, part of the work is dissipated by quantum inner friction. However, if $\omega_1-\omega_0\leq 0$ and $|c_g(0)|^2\geq|c_e(0)|^2$, the system inputs work since $-W_0\geq 0$, with a negative dissipative work $W_{\rm irr}\leq 0$, meaning that the friction decreases the input work. For the adiabatic dynamics, it still satisfies $\xi(t)\propto \tau_0^2/\tau^2$, $W_{\rm irr}\propto -\tau_0^2/\tau^2\approx 0$ and $W(\tau)\approx -W_0$. For the finite-time process, $\xi(t)\geq 0$ which gives $|W(\tau)|<|W_0|$ while $W_{\rm irr}<0$. Thus, the input work is reduced and the quantum inner friction has a positive effect on the efficiency, showing the advantage of quantum inner friction.

The heat exchange of system is obtained as $Q(\tau)=2^{-1}\int_0^{\tau} \omega(t) d(|c_e(t)|^2-|c_g(t)|^2)=(|c_g(0)|^2-|c_e(0)|^2)\int_0^{\tau}\omega(t)d\xi(t)$. For the adiabatic dynamics, one has $Q(\tau)\propto \tau^{-1}\approx 0$. For the finite-time process, $\xi(t)> 0$ and $d\xi(t)\neq 0$ which gives $Q(\tau)\neq 0$ and heat exchange occurs between the system and its environment, indicating that the unitary control process is not adiabatic. The heat exchange $Q(\tau)$ can be either positive or negative, corresponding to a net heat absorption or release by the system during the unitary control process, where only the absorbed heat contributes to the total heat absorption when evaluating the efficiency of engines. To obtain these thermodynamic quantities, we need to experimentally measure the evolution of populations $P_g(t)$ and $P_e(t)$ at each stroke, which are experimentally realized via the electron shelving and fluorescence detection (see Experimental setup), and the work, heat, and efficiency are then computed from the above formulas based on the measured populations.

 \begin{figure}[htp]
  	\centering
%  %Scheme and control
 %\includegraphics[width=7.5cm,height=3.9cm]{Fig1-1.pdf} 
 \includegraphics[width=0.75\linewidth]{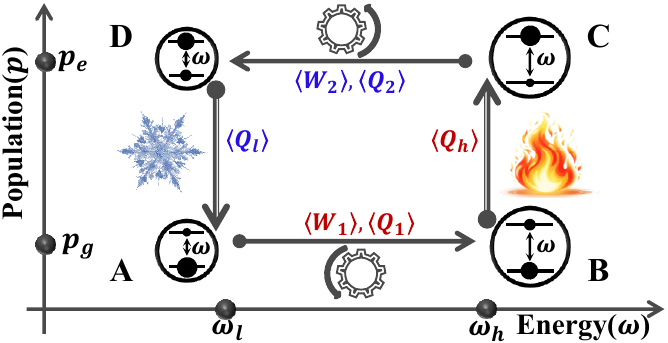}
 \caption{Scheme of quantum Otto engine, where the engine consists of four strokes: (i) Unitary compression stroke (A $\mapsto$ B), during which the system evolves under a time-dependent eigenfrequency $\omega(t)$;  (ii) High-frequency isochoric stroke (B $\mapsto$ C), where the system absorbs heat while the eigenfrequency remains constant;  (iii) Unitary expansion stroke (C $\mapsto$ D), implemented by reversing the protocol used in stroke (i), but with different durations;  (iv) Low-frequency isochoric stroke (D $\mapsto$ A), during which the system releases heat and returns to the initial thermal state. 
% (b) Set-up of our five-segment linear ion trap with a $^{40}\text{Ca}^{+}$ ion confined at the trap center. The red and green electrodes correspond to the radio-frequency (rf) and direct-current (dc) electrodes, which are used to trap ion and control its position, respectively. The inset shows the relevant energy-levels to implement the quantum Otto engine. The effective dual dissipative processeses $|e\rangle\mapsto |g\rangle$ and $|g\rangle\mapsto |e\rangle$ are realized by the assist of 397~nm-$\sigma_{\mp}$ lasers, respectively (see End Matter), while the unitary control process is implemented by the microwave driving. 
}
 \label{Fig1}
 \end{figure} 
 
\textit{The Otto engine and its efficiency$-$}As shown in Fig.~\ref{Fig1}, we construct the quantum Otto engine by combining two RFI unitary strokes (compression and expansion) and two frequency-independent isochoric thermalization strokes (high-temperature isochoric and low-temperature isochoric), where the corresponding durations are given as $\tau_{c,e,h,l}$ and the total duration of cycle is $\tau_{\rm cyc}=\tau_c+\tau_h+\tau_e+\tau_l$. The initial state, as well as the state after the isochoric exothermic or endothermic stroke, is in thermal equilibrium with the corresponding bath: $\rho_k=\exp(-\beta_kH_k)/Z_k$ with $k=l,h$ and the inverse temperatures $\beta_h<\beta_l$, $H_k=\omega_k\sigma_z/2$ and $Z_k=\mathrm{Tr}[\exp(-\beta_k H_k)]$ are the Hamiltonian and partition function, respectively. Therefore, no additional quantum resources, such as initial coherent states or squeezed heat baths, are employed to enhance the engine efficiency. 
 
The system evolves through the four strokes as
\begin{equation}
\rho_l\mapsto \rho(\tau_c)\mapsto\rho_h\mapsto\rho(\tau_c+\tau_h+\tau_e)\mapsto \rho_l, 
\end{equation}
where the thermal equilibrium states $\rho_{l}$ and $\rho_{h}$, only containing the diagonal terms, are obtained through the thermalization process by coupling the system to the low and high temperature heat reservoirs, respectively. In our experiment, the thermalization processes are realized via dual dissipative processes (Supplementary Information section 1 and 5). The states in the cycle satisfy the following relations $ \rho(\tau_c)=U_{c}\rho_{l}U^{\dagger}_{c}$, $\rho_{h}=\mathcal{E}_h[\rho(\tau_c)]$, $\rho(\tau_c+\tau_h+\tau_e)=U_{e} \rho_{h}U^{\dagger}_{e}$, and $ \rho_{l}=\mathcal{E}_l[\rho(\tau_c+\tau_h+\tau_e)]$, where the unitary evolution operators are given as $U_{c}=\mathcal{T}\exp(-i\int_0^{t}H(\iota) d\iota)$ and $U_{e}=\mathcal{T}\exp(-i\int_0^{t}H(\tau_e-\iota) d\iota)$, and $\mathcal{E}_l$ and $\mathcal{E}_h$ denote these two thermalization maps. 

The net work performed in one cycle of a quantum Otto heat engine is given by $W_{\rm cyc}=W_{c}+W_{e}=-W_0+W_{\rm irr}^{c}-W_1+W_{\rm irr}^{e}$, and the heat absorbed by the system is expressed as $Q_{\rm cyc}=Q_{h}+[(1+\text{sign}[Q_{c}]) Q_{c}+(1+\text{sign}[Q_{e}]) Q_{e}]/2$, where the sign function satisfies $\text{sign}[x]=1$ if $x\geq 0$ and  $\text{sign}[x]=-1$ for $x<0$. Without loss of generality, we further assume that the populations satisfy the conditions $ |c_{g}(\tau_c)|^2\geq |c_{g}(\tau_c+\tau_h)|^2$ and $|c_{g}(0)|^2\geq |c_{g}(\tau_c+\tau_h+\tau_e)|^2$, which can guarantee heat absorption during the high-frequency isochoric stroke, i.e. $Q_{h}\geq 0$, and heat release during the low-frequency isochoric stroke, i.e., $Q_{l} \leq 0$. Then, the efficiency of the Otto engine is given by $\eta=-W_{\rm cyc}/Q_{\rm cyc}$, and the power output can be obtained as $P = -W_{\rm cyc}/\tau_{\rm cyc}$, which means that enhancing the efficiency by prolonging the expansion or compression stroke will worsen the power output.   According to the temperature, the Otto heat engine can be further classified into three different working types: (i) the system always operates in the positive temperature regime, for which $|c_g(t)|^2>|c_e(t)|^2$ holds for all $t\in [0, \tau]$; (ii) the system always operates in the negative temperature regime, in which $|c_g(t)|^2<|c_e(t)|^2$ holds for all $t\in [0, \tau]$; (iii) the system operates in the positive temperature for compression stroke and works in the negative temperature for the expansion stroke. More detailed discussions can be found in Supplementary Information~\citep{SM}.

%\noindent\textbf{\large Author contributions}\\
%L.Y. and G.C. conceived the idea. K.C. and J.W. designed the experiments under L.Y. guidance, performed the measurements and analysed the data together with all other authors. L.Y.  carried out the numerical simulation and theoretical analysis under G.C. guidance. L.Y., K.C. and G.C. wrote the manuscript with contributions from all other authors.
%\vspace{10pt}

%\noindent\textbf{\large Competing interests}\\
%The authors declare no competing interests.
%\vspace{10pt}

%\noindent\textbf{\large Additional information}\\
%\textbf{Supplementary information} The supplementary material can be found as the attachment.
%\vspace{10pt}

%\noindent\textbf{Correspondence and requests for materials} should be addressed to  Kaifeng Cui, Leilei Yan or Gang Chen.

\end{document}